\documentclass[a4paper,11pt]{article}
\usepackage{jinstpub}
\usepackage{xspace}

\newcommand{\neutron}{\ensuremath{\text{n}_{\text{eq}}/\text{cm}^2}\xspace}

\title{\boldmath How to operate a compensated LGAD}

\author[a]{S.~Galletto}
\author[b]{N.~Cartiglia}
\author[a,b]{A.~R.~Altamura}
\author[c]{R.~Arcidiacono}
\author[d]{A.~Bisht}
\author[d]{M.~Centis~Vignali}
\author[e]{T.~Croci}
\author[c,b]{M.~Durando}
\author[b]{M.~Ferrero}
\author[f,e]{A.~Fondacci}
\author[a,b]{L.~Massaccesi}
\author[e]{A.~Morozzi}
\author[e,g]{F.~Moscatelli}
\author[e]{D.~Passeri}
\author[d]{G.~Paternoster}
\author[d]{S.~M.~A.~Sarfraz}
\author[b]{F.~Siviero}
\author[a,b]{M.~Tornago}
\author[b]{R.~S.~White}
\author[a,b]{V.~Sola}
\affiliation[a]{Dipartimento di Fisica, Università di Torino, via P. Giuria, Torino, Italy}
\affiliation[b]{INFN sezione di Torino, via P. Giuria, Torino, Italy}
\affiliation[c]{Università del Piemonte Orientale, largo Donegani, Novara, Italy}
\affiliation[d]{Fondazione Bruno Kessler (FBK), via Sommarive, Trento, Italy}
\affiliation[e]{INFN sezione di Perugia, via A. Pascoli, Perugia, Italy}
\affiliation[f]{Dipartimento di Fisica, Università di Perugia, via A. Pascoli, Perugia, Italy}
\affiliation[g]{CNR, Istituto Officina dei Materiali (IOM), via A. Pascoli, Perugia, Italy}

\emailAdd{simone.galletto@unito.it}

\abstract{
This contribution presents a parametric analysis and TCAD simulations of the radiation resistance of compensated LGADs.
In such designs, the gain layer is engineered through compensation of acceptor and donor dopants.
Following radiation-induced deactivation of donor and acceptor atoms in the gain layer, the goal is to preserve the multiplication mechanism beyond the radiation tolerance of current LGAD technology of 2$\times$10$^{15}$~\neutron for 50~\textmu m-thick sensors.
The conditions under which compensated LGADs may achieve improved radiation hardness with respect to conventional LGAD technology are presented.
Starting from assumptions regarding acceptor and donor deactivation rates, the optimal initial concentrations that maximize the extent of LGAD radiation tolerance is computed.
If, as preliminary observations suggest, the donor removal rate exceeds that of the acceptor, compensated LGADs would need to be designed to operate initially under a high external bias close to the single-event burnout limit.
}


\makeatletter
\gdef\@fpheader{Published in \href{https://doi.org/10.1088/1748-0221/21/08/C08012}{JINST 21 (2026) C08012}}
\makeatother

\begin{document}
\maketitle
\flushbottom

\section{Introduction}
The low gain avalanche diode (LGAD) technology \cite{PELLEGRINI201412} makes use of a moderate internal gain ($\sim$10-50) to achieve time resolution of around 30~ps.
Recent developments of this technology, such as trench-isolated LGADs (TI-LGADs)~\cite{TI-LGAD}, achieve spatial resolution down to 10 \textmu m by decreasing the sensor dead area, while AC-LGADs~\cite{8846722} obtain similar results by using charge sharing.
For these reasons, LGADs are a viable technology for 4D particle tracking~\cite{CARTIGLIA-4Dtracking}.

\noindent When exposed to radiation, the gain implant of LGADs undergoes a deactivation through the acceptor removal mechanism \cite{Moll:2020}.
Carbon co-implantation in the gain implant region has led to improvements in radiation tolerance, as it decreases the acceptor removal rate up to a factor of three, with respect to standard LGADs \cite{FERRERO201916}.
The reduction in electric field caused by the gain implant removal can be counterbalanced by an increase in the external bias voltage.
However, the increment of bias is only possible up to the occurrence of single-event burnout (SEB), a destructive phenomenon originating from a high-momentum charged particle crossing the device when the electric field exceeds a threshold value in the entire substrate region, regardless of the irradiation level.
In 50 \textmu m-thick PiN and LGAD sensors, the critical electric field has been measured to be 110-120 kV/cm \cite{SEB-Ferrero}, which corresponds to an applied external bias of 550-600~V.

\noindent At present, the gain mechanism has been maintained up to 2.5$\times$10$^{15}$~\neutron in thin carbonated LGADs \cite{WHITE2024169798}.
In order to enable 4D tracking in future hadron collider experiments, detectors able to operate efficiently up to fluences of 10$^{17}$~\neutron are needed.

\noindent The compensated design of the gain layer \cite{SOLA2022167232} aims to improve the radiation tolerance of LGAD sensors by obtaining the multiplication implant as a superposition of acceptor and donor dopants.
The main challenge in exploiting this design is to engineer the initial dopant doses such that the effective doping variation caused by irradiation can be controlled by changes in the external bias voltage across the whole detector lifespan.

\noindent Section \ref{sec:2} briefly summarizes the state-of-the-art knowledge on dopant concentration variation with fluence, while Section \ref{sec:3} investigates the impact of the donor removal rate on the expected compensated LGAD radiation tolerance capabilities.
Lastly, Section \ref{sec:4} presents a TCAD investigation of the compensated LGAD design before and after irradiation.
\section{Variation in doping densities}
\label{sec:2}
In harsh radiation environments, displacement damage produces electrically active defects in the silicon lattice. Among the resulting effects, discussed in detail in \cite{Moll-displacement}, variations in doping densities are especially detrimental to LGAD sensors, as they directly impact the multiplication mechanism.
Equation \ref{eq:dopants-variation} describes how the effective doping density evolves as a function of the fluence~$\Phi$:
\begin{equation}
    \label{eq:dopants-variation}
    \text{N}_\text{eff}(\Phi)=\text{N}_\text{A}(0)\text{e}^{-\text{c}_\text{A} \Phi} - \text{N}_\text{D}(0)\text{e}^{- \text{c}_\text{D} \Phi}+\text{N}_\text{bulk}(\Phi),\footnote{For simplicity, contrary to what is often used, $\text{N}_\text{eff}$ is considered positive if the effective doping is p-type and negative if the effective doping is n-type. This means that positive $\text{N}_\text{eff}$ indicates negative space charge and vice versa.}
\end{equation}
where $\text{N}_\text{A,D}(0)$ are the initial concentrations of acceptors and donors, $\text{c}_\text{A,D}$ are the acceptor and donor removal coefficients and $\text{N}_\text{bulk}$ is a term accounting for the introduction of acceptor-like defects. The latter term can be parametrized empirically as follows:
\begin{equation}
\label{eq:acceptor-creation}
\text{N}_{\text{bulk}}(\Phi) =
    \begin{cases}
      \text{N}_\text{bulk}(0) + \text{g}_\text{c} \times \Phi \qquad \qquad \qquad \qquad \quad \  \text{if} \ \Phi \le 3\times10^{15} \  \text{n}_{\text{eq}}/\text{cm}^2 \\
       \text{N}_\text{bulk}(0) + 4.17\times10^{13} \cdot \text{ln}(\Phi)-\text{par}  \qquad \text{if} \ \Phi > 3\times10^{15} \  \text{n}_{\text{eq}}/\text{cm}^2, \\
    \end{cases}
\end{equation}
where $\text{g}_\text{c} = 0.0266$ cm$^{-1}$ and $\text{par}=1.41 \times 10^{15}$ cm$^{-3}$ \cite{Morozzi:2024-PerugiaModel}.
Dopant removal in the bulk is neglected as sensors are fabricated using high resistivity silicon.
Equation \ref{eq:acceptor-creation} accounts for the observed saturation in the increase of the bulk effective doping concentration with fluence, following the transition from linear to logarithmic.
In Equation \ref{eq:dopants-variation} the acceptor and donor removal coefficients depend on the initial doping concentration of acceptors and donors.
In p-doped sensors the dependence of c$_\text{A}$ on N$_\text{A}(0)$ has been widely studied and can be parametrized as follows:
\begin{equation}
\label{eq:cA}
    \text{c}_\text{A} = \frac{\rho_\text{Si} \cdot \sigma_\text{Si} \cdot \text{k}_\text{cap} \cdot \text{N}_\text{Int}}{0.63 \cdot \text{N}_\text{A}(0)} \cdot \frac{1}{1+\left( \frac{\text{N}_\text{Ao}}{\text{N}_\text{A}(0)}\right)^{2/3}},
\end{equation}
where $\rho_\text{Si} = 5 \cdot 10^{22} \ \text{cm}^{-3}$ is the silicon atomic density, N$_\text{Int}$ is the number of defects created during the interaction, k$_\text{cap}$ is the probability that a defect captures an acceptor, $\sigma_\text{Si}$ is the radiation–silicon cross-section, and $\text{N}_\text{Ao}$ is a fit parameter. 
The coefficient k$_\text{cap}$ depends on the gain implant doping and on impurities such as carbon or oxygen.
Equations \ref{eq:acceptor-creation} and \ref{eq:cA} constitute the so-called \emph{Torino parameterizations} \cite{FERRERO201916}.

\noindent A growing amount of evidence suggests that, at doping concentrations relevant for LGADs (10$^{16}$–10$^{17}$ atoms/cm$^3$), the donor removal rate is higher than that of acceptors.
Studies on donor removal in compensated LGADs \cite{FONDACCI_DONOR} and nLGAD sensors \cite{Manojlovic_DONOR} consistently report faster donor deactivation.
However, a recent study analyzing compensated LGADs produced by Hamamatsu Photonics  K.K. \cite{Koji} suggests the existence of an interplay between donor and acceptor removal mechanisms resulting in similar deactivation rates for donors and acceptors.

\section{Gain implant doping and electric field evolution with fluence in compensated LGADs}
\label{sec:3}
\begin{figure}[htbp]
    \centering
    \includegraphics[width=0.63\linewidth]{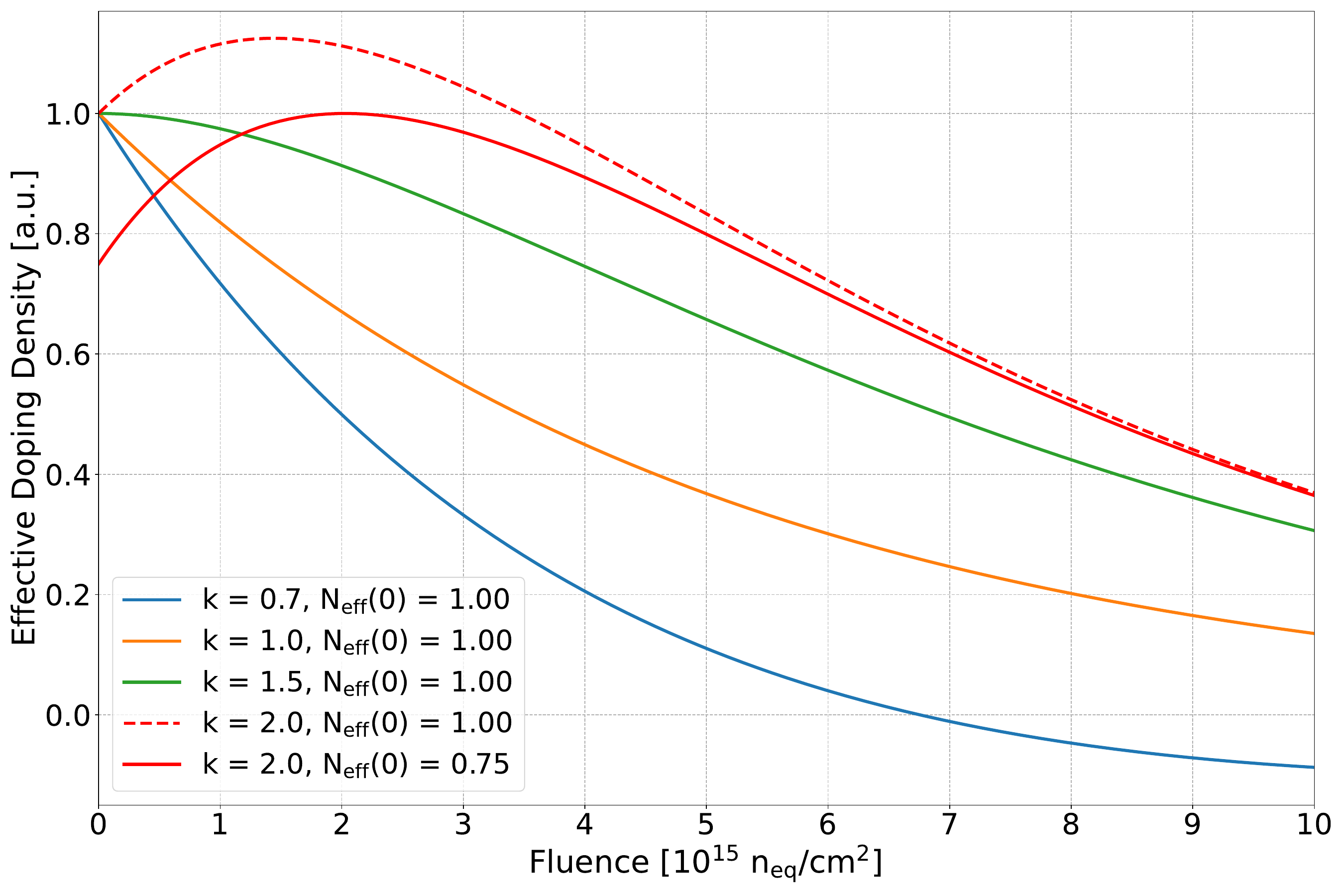}
    \caption{Evolution with fluence of the effective doping density in a compensated LGAD for different values of k=$\text{c}_\text{D}$/$\text{c}_\text{A}$. $\text{N}_\text{A}(0)=3$ and $\text{c}_\text{A} = 2\cdot 10^{-16} \ \text{cm}^2$ are considered. $\text{N}_\text{D}(0)=\text{N}_\text{A}(0)-1$, except for the k=2 case for which $\text{N}_\text{D}(0)=\text{N}_\text{A}(0)-0.75$ is also considered.}
    \label{fig:different-k}
\end{figure}

In a compensated LGAD, the effective gain implant results from the algebraic sum of the p-type and n-type dopant profiles.
The effective doping density, normalized to one, is therefore given by:
\begin{equation}
\label{eq:normalized_Neff}
    \text{N}_\text{eff}(0) = \text{N}_\text{A}(0) - \text{N}_\text{D}(0) = 1.
\end{equation}
The reference unit of $\text{N}_\text{eff}(0)$ corresponds to a doping concentration in the range $(2-6)\times10^{16} \ \text{cm}^{-3}$ depending on the implants depth.
Note that Equation \ref{eq:normalized_Neff} also includes the standard LGAD case, for which N$_\text{D}(0) = 0$.
As discussed in Section \ref{sec:2}, multiple studies show a faster deactivation rate for donors.
On the contrary, no study has proven or excluded an interplay between donor and acceptor deactivation at the doping concentration of interest for compensated LGADs (10$^{16}$-10$^{17}$ atoms/$\text{cm}^3$).
Aiming to address the most general case, for a given compensated gain implant it can be written:
\begin{equation}
    \text{c}_\text{D} = \text{k} \times \text{c}_\text{A} \qquad \qquad \text{with k}>0.
\end{equation}
Considering that the $\text{N}_{\text{bulk}}(\Phi)$ term in Equation \ref{eq:dopants-variation} is negligible in the gain implant region, it takes the form:
\begin{equation}
    \text{N}_\text{eff}(\Phi)=\text{N}_\text{A}(0)\text{e}^{-\text{c}_\text{A} \Phi} - (\text{N}_\text{A}(0)-1)\text{e}^{-\text{k} \text{c}_\text{A} \Phi}.
\end{equation}
The value of k, i.e. the ratio between donor and acceptor removal coefficients, acquires a crucial meaning as it determines the trend of N$_\text{eff}$ as a function of the fluence. Four different scenarios can be identified:
\begin{enumerate}
    \item[1)] $\text{k}<1$: N$_\text{eff}$ decreases with a faster rate than what would happen in a standard LGAD exhibiting the same acceptor removal coefficient c$_\text{A}$. This condition would produce a type inversion of the gain implant after heavy irradiation.
    \item[2)] $\text{k} \sim 1$:  N$_\text{eff}$ decreases with a rate comparable to a standard LGAD exhibiting the same acceptor removal coefficient c$_\text{A}$.
    \item[3)] $1<\text{k}\le \frac{\text{N}_\text{A}(0)}{\text{N}_\text{D}(0)}$: N$_\text{eff}$ decreases more slowly than would be expected for a standard LGAD with an identical acceptor removal coefficient c$_\text{A}$.
    \item[4)] $\text{k}> \frac{\text{N}_\text{A}(0)}{\text{N}_\text{D}(0)}$: N$_\text{eff}$ increases and then decreases. The initial increase in the effective doping density following moderate irradiation can lead to uncontrolled gain. This condition implies that the initial value of \( \text{N}_{\mathrm{eff}}(0) \) must be lower than that of a standard LGAD, while still remaining high enough to ensure controlled charge multiplication.
\end{enumerate}
The four trends are depicted in Figure \ref{fig:different-k}, where $\text{N}_\text{A}(0)=3$ and $\text{c}_\text{A} = 2\cdot 10^{-16} \ \text{cm}^2$ have been considered.
Among the cases illustrated, scenario four takes on relevant importance since it is the one exhibiting the best radiation tolerance.
Furthermore, scenario three can, in most cases, be turned into scenario four by increasing the initial acceptor density, as $\text{N}_\text{A}(0)/{\text{N}_\text{D}(0)}$ approaches one for large values of N$_\text{A}(0)$.
Scenario four is also consistent with current understanding of donor removal, which indicates a more rapid deactivation of donor species.

\begin{figure}[htbp]
    \centering
    \includegraphics[width=1\linewidth]{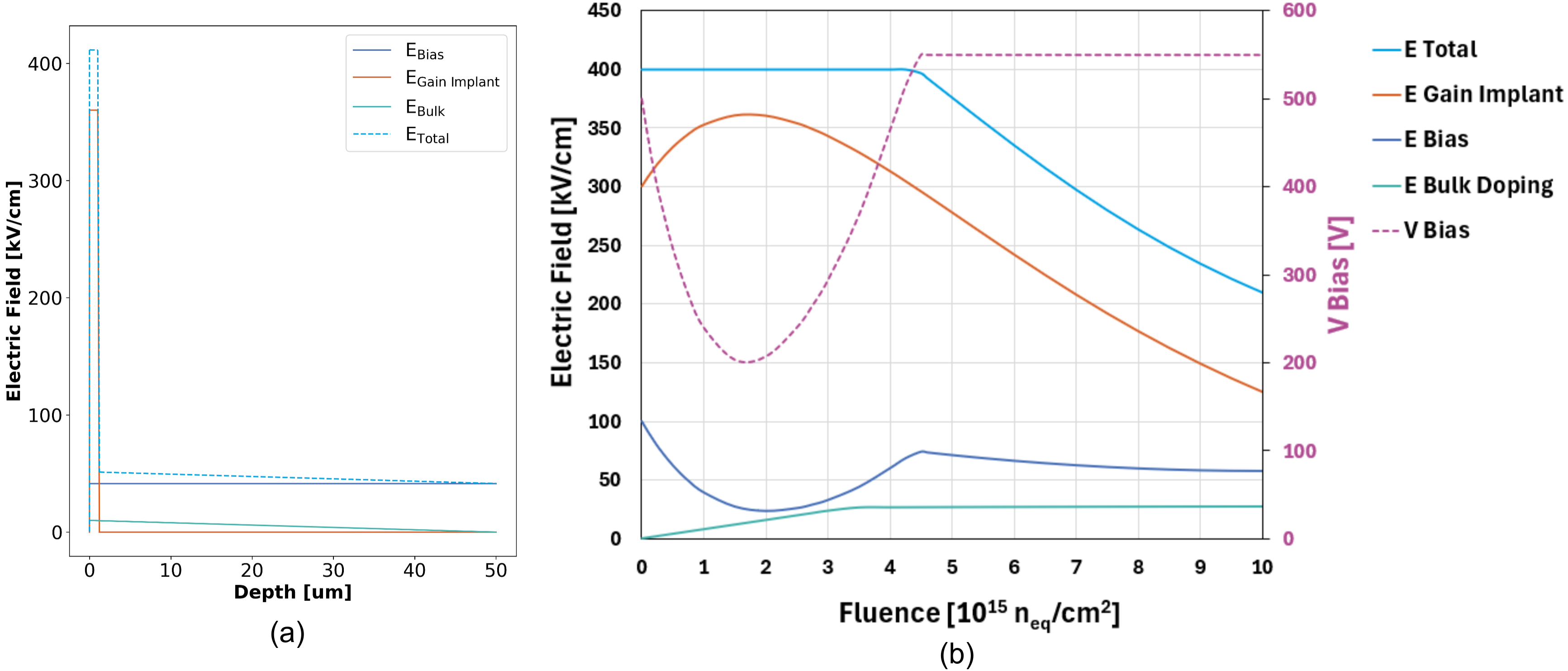}
    \caption{(a) The three components of the electric field in a 50 \textmu m-thick LGAD sensor as showed by the WeightField2 fast simulator \cite{CENNA2015149}. (b) Evolution of the electric field in the gain layer region as a function of fluence in a 50~\textmu m-thick compensated LGAD, with the gain layer doping positioned at 0.5–1~\textmu m from the junction. The initial electric field values are obtained using the WeightField2. 
    The operating voltage is reported on the secondary axis.
    }
    \label{fig:EFvsFluence}
\end{figure}

\noindent The particularity of the $\text{k}>{\text{N}_\text{A}(0)}/{\text{N}_\text{D}(0)}$ case is that the effective doping density increases in a first range of fluence, therefore the p-type and n-type doses have to be tuned so that $\text{N}_\text{eff}(\Phi)$ is maintained in a range that allows the sensor gain to be controlled by the external bias voltage.
For instance, considering a LGAD with doping gain implant positioned at 0.5-1~\textmu m from the junction, controlled gain is achieved with an optimal electric field of about 400~kV/cm.
The electric field in the gain layer region is given by the sum of three terms (Figure \ref{fig:EFvsFluence}(a) can be used as a reference):
\begin{equation}
    \text{E}_\text{Total} = \text{E}_\text{Gain Implant} + \text{E}_\text{Bulk Doping} + \text{E}_\text{Bias}.
\end{equation}
Before irradiation, a standard 50~\textmu m-thick LGAD is designed to operate at a bias voltage of around 200 V, therefore E$_\text{Bias}$ = 40 kV/cm and the remaining 360 kV/cm are provided by the gain implant doping. The contribution given by the bulk doping is negligible.
After irradiation, the bias is gradually increased to compensate for the reduction of $\text{E}_\text{Gain Implant}$ due to the exponential reduction of acceptor density.
The bulk doping partially contributes to the total electric field as it increases according to Equation \ref{eq:acceptor-creation}.
After an irradiation of 2$\times$10$^{15}$ \neutron, it contributes with around 20~kV/cm.

\noindent In addition, to properly operate the sensor, a minimum voltage to fully deplete the bulk and to ensure high drift velocity must be applied.
The voltage of full depletion of a sensor increases with irradiation being proportional to the effective acceptor density:
\begin{equation}
    \text{V}_\text{FD} \propto \text{N}_\text{A,eff} \cdot \text{d}^2,
\end{equation}
with d being the thickness of the sensor active region. High drift velocity is achieved with an electric field of $\sim 20 \ \text{kV/cm}$, i.e. by applying additional 100 V after sensor full depletion in a 50 \textmu m-thick LGAD.
Given that, in a standard LGAD, the bias is increased to compensate for irradiation, the previous two conditions are always fulfilled across the whole detector life.

\noindent On the contrary, for a compensated LGAD operating in the $\text{k}>{\text{N}_\text{A}(0)}/{\text{N}_\text{D}(0)}$ case, they represent a limiting factor.
In fact, to maximize radiation resistance a different operation strategy, compared to that of standard LGADs, has to be used:
\begin{itemize}
    \item \textbf{Pre-irradiation}: a high operational voltage close to the SEB limit (V$_\text{op} \sim$ 500V for 50 \textmu m-thick sensors) is required due to the initial low net doping in the compensated gain layer. This can be achieved via careful design of the sensor periphery \cite{AnnaRita-popcorn}.
    \item \textbf{Moderate irradiation}: as radiation-induced doping removal occurs, the effective gain density increases, allowing V$_\text{op}$ to be lowered. However, V$_\text{op}$ must still ensure full sensor depletion and high drift velocity.
    \item \textbf{Heavy irradiation}: extensive doping removal eventually depletes the gain layer; V$_\text{op}$ must be increased back to its maximum to maintain performance.
\end{itemize}
This concept is illustrated in Figure \ref{fig:EFvsFluence}(b) where the different contributions to the electric field in the gain layer of a 50 \textmu m-thick compensated LGAD are plotted as a function of the irradiation fluence, assuming $\text{c}_\text{A} = 2\cdot 10^{-16} \ \text{cm}^2$ and $\text{k}=2$. 
As shown, the total electric field is maintained constant, controlled by a change in bias voltage, until 4$\times$10$^{15}$~\neutron.
At the same time, the electric field in the bulk ($\text{E}_\text{Bias}$) never drops below 20 kV/cm, allowing a high drift velocity.

\noindent This approach allows the calculation of the initial doses of acceptors and donors that maximize the radiation tolerance of a compensated LGAD.
Given an assumption for $\text{c}_\text{A}$ and $\text{k}$, the variation in effective doping density is determined solely by the initial dopant doses.
Section \ref{sec:4} extends this model using TCAD simulations and includes modeling of radiation-induced damage effects. 

\section{TCAD investigation of compensated LGADs}
\label{sec:4}
This section presents a TCAD investigation of the compensated LGAD design before and after irradiation. TCAD simulation is essential to assess radiation tolerance, as it enables the modeling of radiation damage and the evaluation of sensor performance under irradiated conditions, including the effects of high leakage current and reduced charge collection efficiency.

\noindent The simulated compensated LGAD is a 2D structure consisting of a 50 \textmu m-thick high-resistivity bulk (N$_\text{bulk}$ = 10$^{10}$ cm$^{-3}$) that terminates with a highly-doped substrate wafer (N$_\text{sub}$ = 2×10$^{19}$ cm$^{-3}$) on the backside.
A 1 \textmu m-thick silicon dioxide layer is positioned on the top of the substrate.
The sensor incorporates three distinct doping profiles: an arsenic implant forming the ohmic contact, and boron and phosphorus implants employed to realize the compensated gain region.
The profiles have been obtained using Silvaco TCAD process simulations, whose parameters, such as implantation energy, annealing temperature and time, have been tuned to reproduce the profile shapes of the Fondazione Bruno Kessler EXFLU1 production \cite{SOLA-firstbatch}.
A quasi-stationary simulation of each device was carried out, using the Massey avalanche model \cite{Massey-mod}, whose parameters have been optimized according to \cite{Massey-opt}.
The simulations before irradiation were carried out at a temperature of 298 K, while post-irradiation simulations were performed at 248 K, as lowering the operating temperature is a standard procedure to limit leakage current in heavily irradiated sensors. 
Radiation damage was modeled using the \emph{New Univ. of Perugia Radiation Damage Model} \cite{Morozzi:2024-PerugiaModel}, and a novel approach was adopted to account for implant deactivation. 
To consider the faster deactivation of the implant tails, each point in the doping profiles was scaled using Equation \ref{eq:dopants-variation}, with the doping removal coefficients computed according to Equation \ref{eq:cA}. 
The effect of carbon co-implantation was modeled by dividing the obtained value of c$_\text{A}$ by a factor chosen between two and three.
The donor removal coefficient was calculated similarly by multiplying by the assumed factor k.
It is worth noting that, in this context, the value of k does not necessarily predict the trend of N$_\text{eff}$ as explained in Section \ref{sec:3}, as, being the boron concentration higher than that of phosphorus, even under the assumption k=1 a faster deactivation for donors is considered by Equation \ref{eq:cA}.

\noindent As a preliminary step, a quasi-stationary simulation of a standard LGAD with carbon co-implantation was performed.
The boron implant was scaled to yield a predicted breakdown voltage of 200 V and, by convention, its dose was set to one as a normalization reference.
The same sensor was simulated after irradiation, showing an increased breakdown voltage of 550~V at a fluence of 1.4$\times$10$^{15}$ \neutron, indicating its radiation tolerance and providing a reference for comparison with compensated LGADs.

\begin{figure}[htbp]
    \centering
    \includegraphics[width=1\linewidth]{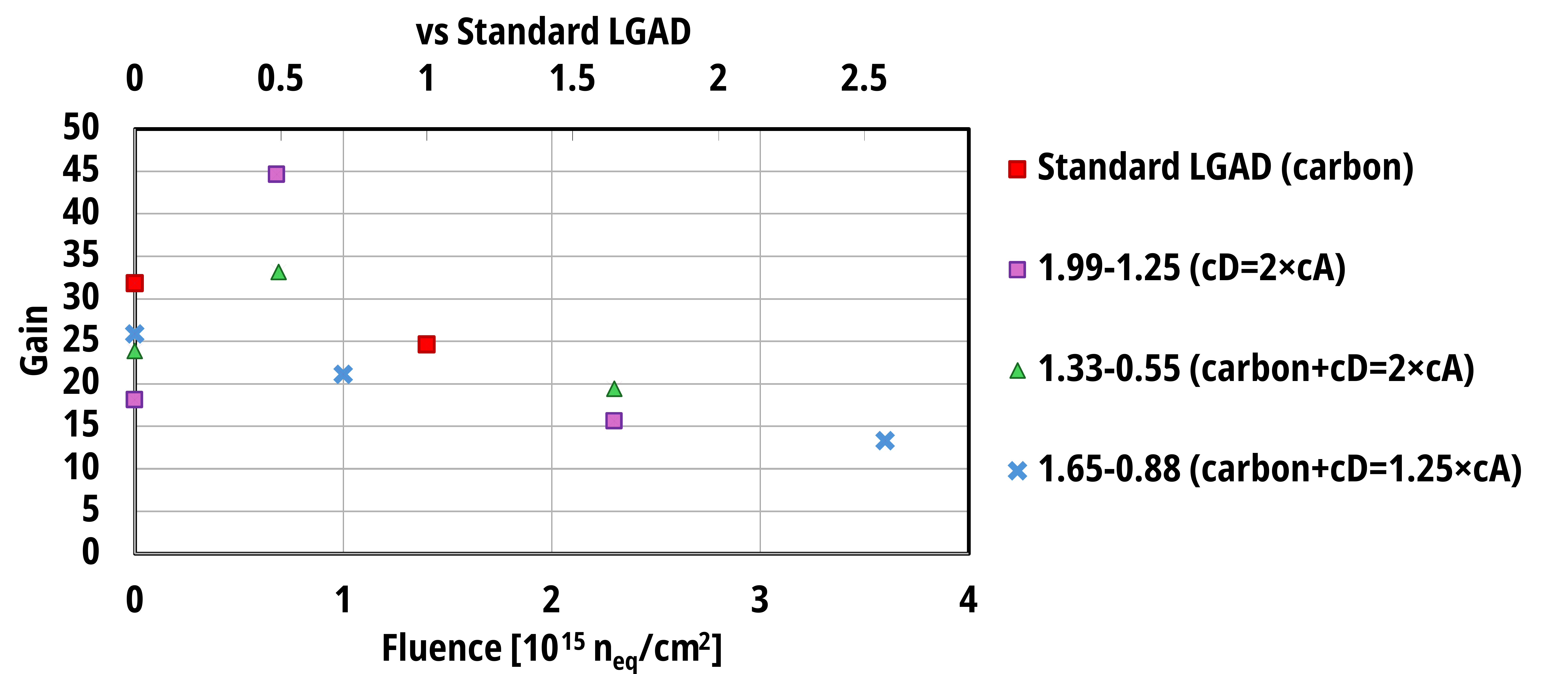}
    \caption{Gain as a function of fluence for a standard LGAD with carbon co-implantation and for three compensated LGAD under different assumptions on acceptor and donor removal coefficients.}
    \label{fig:gainvsFluence}
\end{figure}

\noindent Given the assumptions on the c$_\text{A}$ and c$_\text{D}$ coefficients, the simulation workflow for compensated LGAD sensors comprises the following steps.
First, the doses of the boron and phosphorus profiles are selected such that the simulated breakdown voltage before irradiation is approximately 550~V.
Next, the device is simulated at the fluence corresponding to the maximum in the effective doping, verifying that the electric field remains above 20~kV/cm throughout the entire sensor thickness. 
Finally, the device is simulated after heavy irradiation to determine the fluence at which the breakdown voltage increases again to approximately 550~V. This fluence point is taken as the expected radiation tolerance of the device.
The internal gain was evaluated for each of these steps by simulating the signal obtained by a minimum-ionizing particle crossing the device, following the procedure described in~\cite{Croci-heavyion}.
The gain is obtained as the ratio between the collected charge in the LGAD sensor and the collected charge in a PIN sensor with the same geometry, considering the same bias $\text{V}_\text{op}$, temperature of operation T, and irradiation fluence~$\Phi$:
\begin{equation}
    \text{Gain} = \frac{\text{Q}_\text{LGAD}(\text{V}_\text{op}, \text{T}, \Phi)}{\text{Q}_\text{PIN}(\text{V}_\text{op}, \text{T}, \Phi)}.
\end{equation}
The gain was evaluated at an operating voltage of 500 V for compensated LGADs before irradiation, as well as for both compensated and standard LGADs after heavy irradiation. 
For moderate irradiation fluences, a lower operating voltage of 150~V was used.
Table \ref{tab:summary} summarizes the obtained results, and Figure \ref{fig:gainvsFluence} shows the gain as a function of fluence for a carbonated LGAD (i.e. assuming c$_\text{A}$=1/3 standard c$_\text{A}$) and for compensated LGAD sensors under different assumptions of c$_\text{A}$ and c$_\text{D}$.
The gain is maintained above 10 in every configuration.
\begin{table}[htbp]
\centering
\begin{tabular}{c|c|c|c|c}
\hline
c$_\text{A}$&c$_\text{D}$&Compensation&Radiation Tolerance&vs Standard LGAD\\
\hline
$1/3$ standard & -- & Standard LGAD (carbon) & 1.4$\times$10$^{15}$ \neutron & 1.00\\
standard & 2$\times$c$_\text{A}$ & 1.99 - 1.25 & 2.3$\times$10$^{15}$ \neutron & 1.64\\
$1/2$ standard & 2$\times$c$_\text{A}$ & 1.33 - 0.55 (carbon) & 2.3$\times$10$^{15}$ \neutron & 1.64\\
$1/2$ standard & 1.25$\times$c$_\text{A}$ & 1.65 - 0.88 (carbon) & 3.6$\times$10$^{15}$ \neutron & 2.57\\
\hline
\end{tabular}
\caption{Summary of the compensation doses with their expected radiation tolerance.}
\label{tab:summary}
\end{table}

\noindent Considering, as measured in \cite{FONDACCI_DONOR}, a deactivation rate of donors twice as fast as that of acceptors, compensated LGAD sensors are expected to be around 60\% more radiation hard than standard carbonated LGADs.
Notably, although the carbon co-implantation can be suitable to accomplish the favorable $\text{k}> \text{N}_\text{A}(0) / \text{N}_\text{D}(0)$ condition by reducing the acceptor removal rate, it is not expected to further improve radiation tolerance if the deactivation of donors is significantly faster than that of acceptors.
An improvement is possible by also reducing the donor deactivation rate.

\noindent Assuming c$_\text{D}$=1.25$\times$c$_\text{A}$ and carbon, compensated LGADs are expected to be over 2.5 times more radiation tolerant than state-of-the-art LGADs.
\section{Summary and outlook}
The compensated design of the gain layer represents a promising prospect to improve radiation tolerance of LGAD sensors beyond the current limit of 2$\times$10$^{15}$ \neutron.
The improvement in radiation hardness is possible if the deactivation rate of donor atoms is faster than that of acceptors.
In this scenario, the compensated LGAD sensors must be designed to initially operate close to the SEB limit.
The effective doping is expected to increase after moderate irradiation, therefore the initial doping doses must be properly tuned to avoid bias conditions not sufficient to fully deplete the sensor.
Based on current understanding of doping removal, compensated LGADs are expected to be $\sim$60\% more radiation hard than conventional carbonated LGADs.
Compensated LGADs represent a viable option in the reach for 4D tracking for fluences below 1$\times$10$^{16}$\neutron.   
To further enhance the radiation tolerance of compensated LGADs, up to 1$\times$10$^{17}$\neutron, systematic studies are needed to quantify the donor deactivation rate across different doping concentrations, as well as to investigate its interaction with acceptor removal and the effect of other elements, such as carbon and oxygen.

\acknowledgments

Funded by the European Union. Views and opinions expressed are, however, those of the authors only and do not necessarily reflect those of the European Union or the European Research Council Executive Agency. Neither the European Union nor the granting authority can be held responsible for them. This work is supported by an ERC grant (CompleX, 101124288).

\providecommand{\href}[2]{#2}\begingroup\raggedright\endgroup

\end{document}